\documentclass[aps,prb,reprint,longbibliography]{revtex4-2}

\usepackage{graphicx}
\usepackage{float}
\usepackage{amsfonts,amsmath,amssymb}
\usepackage{amsthm}
\usepackage[normalem]{ulem}
\usepackage{dsfont,bm}
\usepackage{amsbsy}
\usepackage[colorlinks=true,linkcolor=blue,pagecolor=blue,filecolor=blue,menucolor=blue,urlcolor=blue,citecolor=blue,anchorcolor=blue]{hyperref}
\usepackage{mathbbol}
\usepackage{appendix}
\usepackage{sidecap}
\usepackage{xcolor}

\begin{document}

\title{Josephson diode effect and $4\pi$-periodic pure spin supercurrent in $p_x$-wave triplet superconductor/$p$-wave magnet junctions}

\author{Sara Sabzi}

\affiliation{Department of Physics, Bu-Ali Sina University, Hamadan, Iran}

\author{Morteza Salehi}
\email{ m.salehi@basu.ac.ir}
\affiliation{Department of Physics, Bu-Ali Sina University, Hamadan, Iran}

\date{\today}

\begin{abstract}
We investigate the channel-resolved Andreev bound states, nonreciprocal quantum transport, and topological Majorana properties of a two-dimensional ballistic Josephson junction composed of equal-spin $p_x$-wave triplet superconductors coupled across a $p$-wave unconventional magnet with momentum-dependent spin splitting $(\alpha_x, \alpha_y)$ and a uniform Zeeman field $m_0$. Within the Bogoliubov--de Gennes scattering formalism in the short-junction limit, the decoupled spin sectors yield an unsquared secular equation. When both $p$-wave components and the Zeeman field are present, the combined breaking of inversion and time-reversal symmetries leads to spin-asymmetric interference, producing a robust Josephson diode effect with an efficiency of $\simeq 20\%$. This diode effect reverses polarity across the line $2\alpha_x L = \pi/2$ and vanishes once the minority spin band is depleted, demonstrating that two-band interference is essential. Conversely, in the high-symmetry limit ($m_0 = 0$ and $\alpha_y = 0$), electron--hole momentum mismatch vanishes, protecting zero-energy crossings against normal reflection and yielding $4\pi$-periodic Majorana-mediated bound states. Tuning $\alpha_x L = \pi/2$ places the two spin channels in exact antiphase, completely eliminating the net charge supercurrent while maximizing a dissipationless $4\pi$-periodic pure spin supercurrent. Finally, we construct an effective low-energy Majorana tunneling Hamiltonian and evaluate channel-resolved bulk and junction $\mathbb{Z}_2$ invariants, identifying even and odd ground-state spin-parity phases. Our findings establish equal-spin $p_x$-wave triplet superconductor/$p$-wave magnet junctions as a suitable platform for realizing low-power devices in future superconducting spintronics.
\end{abstract}
\maketitle

\section{Introduction}
\label{sec:intro}

A supercurrent can carry spin as well as charge~\cite{eschrig2011,linder2015,eschrig2015}. In a ferromagnet, the exchange field limits the distance over which spin-singlet pairs can travel~\cite{buzdin2005,bergeret2005}. Equal-spin triplet pairs can travel farther. They can form when the magnetization changes direction or when scattering at an interface depends on spin~\cite{braude2007,houzet2007,asano2007}. Experiments on magnetic Josephson junctions have found evidence for such long-range triplet currents~\cite{keizer2006,khaire2010,robinson2010}. A pure spin supercurrent requires one more condition: the two spin channels must carry equal charge currents in opposite directions. Their charge currents then cancel, but their spin currents add~\cite{grein2009}.

A different question is whether a junction can carry more charge current in one direction than in the other. This is the Josephson diode effect (JDE) \cite{davydova2022,Tanaka2022PRB,Zhang2022PRX}. It is defined by unequal critical current magnitudes, $|I_c^+|\ne|I_c^-|$. Experiments have observed the diode effect in superconducting films~\cite{ando2020,nadeem2023} and in several types of Josephson junction~\cite{baumgartner2022,wu2022_nat,pal2022,Turini2022NL,Orban2026CP}. In a junction, breaking inversion and time-reversal symmetries allows this asymmetry, but does not guarantee it. For example, a phase shift in a sinusoidal current--phase relation moves the two extrema without changing their magnitudes. Higher harmonics with different phase shifts can make the magnitudes unequal~\cite{davydova2022,souto2022,Schulz2025PRB}. Finite pair momentum is another important ingredient in theories of nonreciprocal supercurrent~\cite{yuan2022,ilic2022}.

Compensated magnets offer a way to control spin transport without a net magnetization. Their electronic bands can have a spin splitting that depends on momentum~\cite{hayami2019,gonzalez2021}. In even-parity altermagnets, this splitting has the same sign at $\mathbf{k}$ and $-\mathbf{k}$~\cite{smejkal2022_prx,smejkal2022_landscape,mazin2022}. It affects Andreev reflection and spin filtering at superconducting interfaces~\cite{papaj2023,sun2023,giil2024}. It can also shift Andreev levels and change the phase dependence of the Josephson current~\cite{ouassou2023,beenakker2023,lu2024,cheng2024}. Related studies have examined finite-momentum pairing and the superconducting diode effect in altermagnets~\cite{zhang2024_natcomm,banerjee2024_am,Niebuhr2026ArXiv}.

In a $p$-wave magnet, by contrast, the spin splitting changes sign between $\mathbf{k}$ and $-\mathbf{k}$~\cite{hellenes2023}. In a minimal model, the two spin bands shift in opposite directions in momentum space~\cite{brekke2024,Salehi2025PRB}. Electrical switching of a $p$-wave magnet has also been observed~\cite{song2025}. Recent work has studied tunneling, pair symmetry, and the coexistence of superconductivity and $p$-wave magnetism~\cite{maeda2024,maeda2025,sukhachov2025,Yi2026PRB,Froldi2026PRB,Salehi2025IJOP}. Josephson transport through unconventional magnets has also been studied~\cite{fukaya2025}. Very recently, unconventional $p$-wave magnets have emerged as an attractive, stray-field-free platform for nonreciprocal quantum transport~\cite{brekke2024,song2025}. For instance, a spin Josephson diode effect has been proposed in two-terminal $s$-wave junctions mediated by $p$-wave magnets combined with interfacial Rashba spin-orbit coupling~\cite{Yang2026EPL}, while perfect nonlocal spin and charge diode effects have been predicted in four-terminal geometries with mixed singlet and triplet leads~\cite{Sharma2026PRB}. However, achieving Rashba-free charge supercurrent rectification alongside topologically protected $4\pi$-periodic pure spin supercurrents in a minimal two-terminal triplet geometry remains largely unexplored. Here we ask how the direction of the band shift affects the current when the superconductors on both sides of the magnet already support equal-spin pairs.

\begin{figure}[t]
    \centering
    \includegraphics[width=0.48\textwidth]{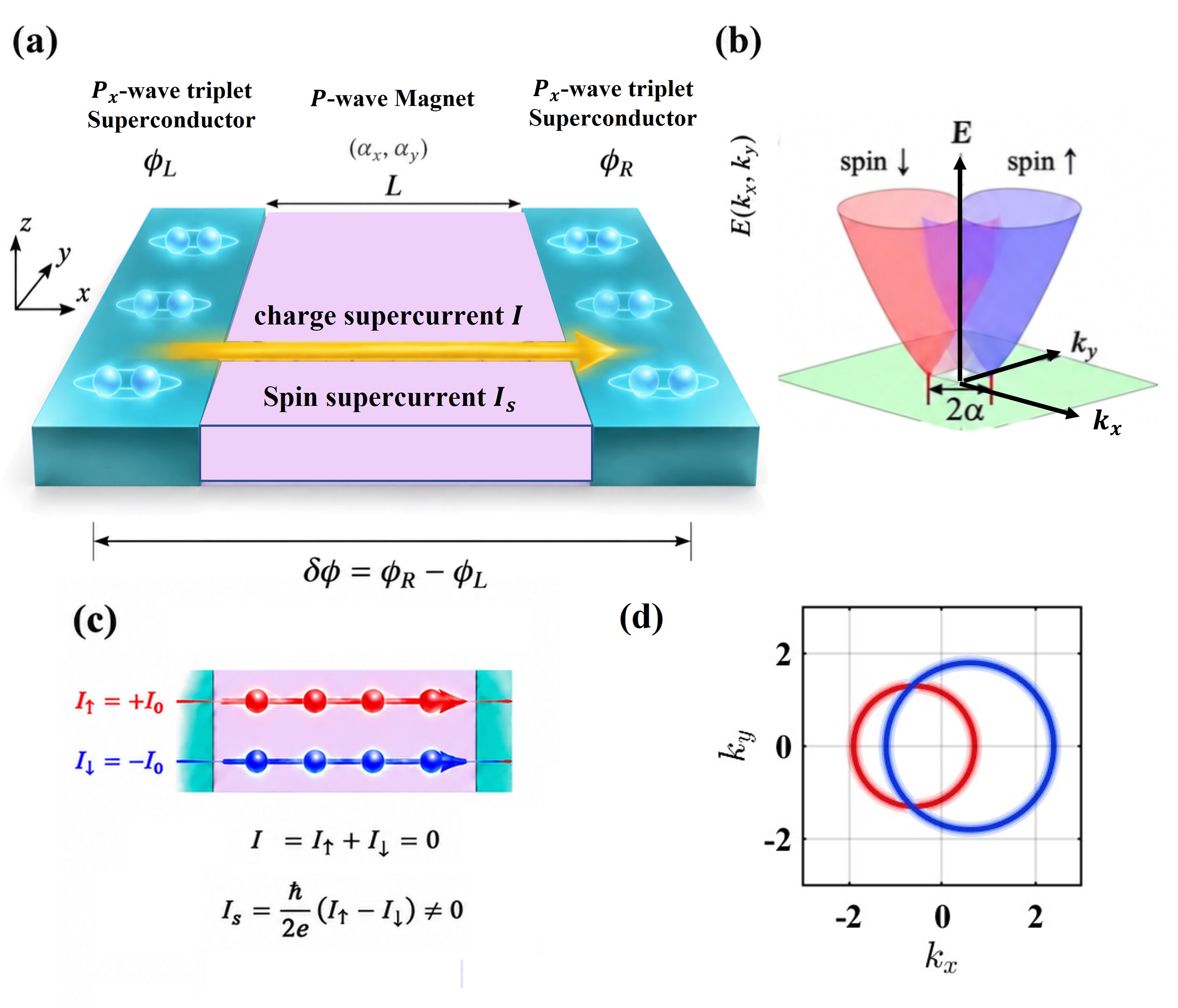}
    \caption{(Color online) 
    (a) Schematic of the two-dimensional ballistic Josephson junction in the $xy$ plane. Two equal-spin $p_x$-wave triplet superconductors with phases $\phi_L$ and $\phi_R$ ($\delta\phi = \phi_R - \phi_L$) are separated by a $p$-wave magnet of length $L$ with momentum shift $(\alpha_x, \alpha_y)$ and Zeeman field $m_0$. Charge ($I$) and spin ($I_s$) supercurrents flow along the $x$ axis. 
    (b) Energy dispersion $E(k_x, k_y)$ of the central $p$-wave magnet, showing spin-split bands separated by $2\boldsymbol{\alpha}$ in momentum space. 
    (c) Principle of the pure spin supercurrent: when the spin-resolved currents are in exact antiphase ($I_\uparrow = -I_\downarrow$), the total charge current vanishes ($I = I_\uparrow + I_\downarrow = 0$), while a pure spin current $I_s \neq 0$ flows across the junction. 
    (d) Spin-split Fermi surfaces in the $(k_x, k_y)$ plane for $\boldsymbol{\alpha} \neq 0$ and $m_0 \neq 0$. The combined shift and unequal radii of the two Fermi circles break effective time-reversal symmetry and enable the JDE.}
    \label{fig:1}
\end{figure}

We consider a short, ballistic junction with two $p_x$-wave superconductors separated by a $p$-wave magnet of length $L$, Fig.\ref{fig:1}(a). The symbol $p_x$ describes the orbital symmetry of the pairs in the leads. In the magnet, $p$ instead describes the symmetry of the spin splitting. There is no spin-flip scattering in our model, so we can follow each spin current separately. We match the Bogoliubov--de Gennes wave functions at the two interfaces. This gives an equation for the Andreev bound-state energies without squaring the equation or losing the sign of the energy.

The two components of the band shift have different effects. The longitudinal component $\alpha_x$ gives the two spin channels opposite phase shifts, $\pm 2\alpha_x L$. The transverse component $\alpha_y$ changes the longitudinal wave numbers of electrons and holes by different amounts at oblique incidence. A uniform Zeeman field $m_0$ makes the two spin channels unequal. When both $m_0$ and $\alpha_x$ are finite, interference between current harmonics can then give a JDE. We compare a harmonic expansion with the critical currents obtained from the full spectrum.

A different regime appears when $m_0=0$ and $\alpha_y=0$. The bound states then cross zero energy even in the presence of normal reflection. Such crossings are expected when Majorana modes couple across a junction between topological superconductors~\cite{kitaev2001,kwon2004,fu2009}. Following a state at fixed fermion parity gives a $4\pi$-periodic branch. At $\alpha_x L=\pi/2$, the currents on the corresponding branches of the two spin channels are equal and opposite. The junction then carries spin without a net charge current, Fig.~\ref{fig:1}(c). This cancellation refers to fixed branch occupations, not to a junction that relaxes to its ground state as the phase changes. We use an effective Majorana Hamiltonian and a channel-resolved $\mathbb{Z}_2$ invariant to examine the crossings and to determine when they survive a finite $\alpha_y$.

The remainder of this paper is organized as follows. In Sec.~\ref{sec:theory}, we introduce the junction geometry, the effective $p$-wave magnet Hamiltonian, the Bogoliubov--de Gennes formalism, and derive the unsquared secular equation for the subgap Andreev bound states. In Sec.~\ref{sec:results}, we present our main transport results: Sec.~\ref{subsec:JDE} examines the Josephson diode effect through both a deep-subgap harmonic expansion and full numerical calculations; Sec.~\ref{subsec:pure_spin} demonstrates the generation of a dissipationless $4\pi$-periodic pure spin supercurrent by tuning $\alpha_x L = \pi/2$; and Sec.~\ref{subsec:majorana_topology} derives the low-energy Majorana tunneling Hamiltonian, evaluates the bulk and junction $\mathbb{Z}_2$ invariants, and explains how transverse spin splitting gaps out the parity-protected crossings. Concluding remarks are presented in Sec.~\ref{sec:conclusion}. Finally, the explicit $8 \times 8$ boundary matching matrix and the derivation of the boundary Majorana wave functions are collected in Appendices~\ref{app:bdg_matrix} and \ref{app:majorana_derivation}, respectively.

\section{Theory and Formalism}
\label{sec:theory}

\subsection{Junction Geometry and $p$-Wave Magnet Hamiltonian}

We study a clean, two-dimensional ballistic Josephson junction in the $xy$ plane, as shown in Fig.~\ref{fig:1}(a). The two interfaces are perpendicular to the $x$ axis. The left superconductor ($x < 0$) has macroscopic phase $\phi_L$, the central $p$-wave magnet ($0 < x < L$) has length $L$, and the right superconductor ($x > L$) has phase $\phi_R$. The superconducting phase difference across the junction is $\delta\phi = \phi_R - \phi_L$. 

Because the system is uniform along the $y$ direction, the transverse momentum $k_y$ is conserved. We assume that the effective electron mass $m$ and the baseline chemical potential $\mu$ are constant across the entire junction. The reference Fermi wave number in the leads is $k_F = \sqrt{2m\mu}/\hbar$.

In the middle region ($0 < x < L$), electrons are described by the $p$-wave magnet Hamiltonian~\cite{brekke2024,maeda2024,fukaya2025} with an added uniform Zeeman field $m_0$,
\begin{equation}
\begin{split}
    H_p(\mathbf{k}) = & \left(\frac{\hbar^2 k^2}{2m} - \mu\right)\sigma_0 - m_0\sigma_z \\
    & + \frac{J}{k_F}(k_x \cos\beta + k_y \sin\beta)\sigma_z,
\end{split}
\label{eq:Hp}
\end{equation}
where $\sigma_0$ and $\sigma_z$ are the identity and third Pauli matrices in spin space. The parameter $J$ is the strength of the momentum-dependent spin splitting, $\beta$ is the angle of the spin-splitting axis relative to the $x$ axis, and $m_0$ is the Zeeman energy. Both $J$ and $m_0$ are nonzero only in the central region ($0 < x < L$).

By completing the square in Eq.~\eqref{eq:Hp}, we define the spin-dependent momentum shift $\boldsymbol{\alpha} = (\alpha_x, \alpha_y)$ and the effective chemical potentials $\mu_{\uparrow(\downarrow)}$,
\begin{equation}
    \boldsymbol{\alpha} = \frac{mJ}{\hbar^2 k_F}(\cos\beta, \sin\beta),
    \label{eq:alpha_def}
\end{equation}
\begin{equation}
    \mu_{\uparrow(\downarrow)} = \mu \pm m_0 + \frac{\hbar^2(\alpha_x^2 + \alpha_y^2)}{2m}.
    \label{eq:mu_spin}
\end{equation}
In this basis, $H_p(\mathbf{k})$ is diagonal in spin space, with eigenvalues
\begin{equation}
    E_{\uparrow(\downarrow)}(\mathbf{k}) = \frac{\hbar^2}{2m}(\mathbf{k} \pm \boldsymbol{\alpha})^2 - \mu_{\uparrow(\downarrow)}.
    \label{eq:Ep_eigen}
\end{equation}
As shown in Fig.~\ref{fig:1}(b), the energy bands are shifted by $2\boldsymbol{\alpha}$ in momentum space. When $m_0 = 0$, both spin subbands have equal effective chemical potentials ($\mu_\uparrow = \mu_\downarrow$), so their Fermi circles have the same radius. When $m_0 \neq 0$, the effective chemical potentials become unequal ($\mu_\uparrow \neq \mu_\downarrow$), which changes the radii of the two Fermi surfaces, Fig.~\ref{fig:1}(d).

\subsection{Bogoliubov--de Gennes Hamiltonian and Triplet Pairing}

To describe quasiparticles in the junction, we use the four-component Nambu spinor $\Psi_{\mathbf{k}} = (c_{\mathbf{k}\uparrow}, c_{\mathbf{k}\downarrow}, c^\dagger_{-\mathbf{k}\uparrow}, c^\dagger_{-\mathbf{k}\downarrow})^T$. The Bogoliubov--de Gennes (BdG) Hamiltonian is \cite{deGennes1966},
\begin{equation}
    \mathcal{H}_{\mathrm{BdG}}(\mathbf{k}) =
    \begin{pmatrix}
        H_p(\mathbf{k}) & \Delta(k_x)\sigma_0 \\[4pt]
        \Delta^*(k_x)\sigma_0 & -H_p^T(-\mathbf{k})
    \end{pmatrix}.
    \label{eq:HBdG4}
\end{equation}
The superconducting leads have equal-spin $p_x$-wave triplet pairing \cite{bergeret2005},
\begin{equation}
    \Delta(k_x) =
    \begin{cases}
        \Delta_0 \dfrac{k_x}{k_F} e^{i\phi_L}, & x < 0, \\[6pt]
        0, & 0 < x < L, \\[6pt]
        \Delta_0 \dfrac{k_x}{k_F} e^{i\phi_R}, & x > L,
    \end{cases}
    \label{eq:Delta}
\end{equation}
where $\Delta_0 > 0$ is the superconducting gap amplitude. This pair potential is odd in momentum, $\Delta(-k_x) = -\Delta(k_x)$, and pairs electrons with the same spin ($\uparrow\uparrow$ and $\downarrow\downarrow$).

Because both $H_p(\mathbf{k})$ and $\Delta(k_x)\sigma_0$ are diagonal in spin space, Eq.~\eqref{eq:HBdG4} decouples into two independent $2\times 2$ blocks. For the spin-up channel, the Hamiltonian is
\begin{equation}
    \mathcal{H}_{\mathrm{BdG},\uparrow}(\mathbf{k}) =
    \begin{pmatrix}
        \dfrac{\hbar^2}{2m}(\mathbf{k}+\boldsymbol{\alpha})^2 - \mu_\uparrow & \Delta(k_x) \\[8pt]
        \Delta^*(k_x) & -\dfrac{\hbar^2}{2m}(\mathbf{k}-\boldsymbol{\alpha})^2 + \mu_\uparrow
    \end{pmatrix}.
    \label{eq:HBdG_up}
\end{equation}
All expressions for the spin-down channel are obtained directly from Eq.~\eqref{eq:HBdG_up} by the replacement
\begin{equation}
    \mu_\uparrow \to \mu_\downarrow, \qquad \alpha_x \to -\alpha_x, \qquad \alpha_y \to -\alpha_y.
    \label{eq:spin_map}
\end{equation}

\subsection{Wave Functions in the Three Regions}

We consider propagating channels in the leads with $|k_y| < k_F$. The longitudinal Fermi wave number, the Fermi velocity, and the channel-dependent gap are
\begin{equation}
    k_x^S = \sqrt{k_F^2 - k_y^2}, \quad v_x^S = \frac{\hbar k_x^S}{m}, \quad \Delta_+ = \Delta_0 \frac{k_x^S}{k_F}.
    \label{eq:leads_param}
\end{equation}
We work in the Andreev approximation, where the energy and gap are much smaller than the longitudinal kinetic energy, $|E|, \Delta_+ \ll \hbar^2 (k_x^S)^2/(2m)$. We focus on subgap states with $|E| < \Delta_+$.

\subsubsection{Middle region ($0 < x < L$)}

In the central magnet ($\Delta = 0$), electrons and holes are decoupled. At energy $E$, their longitudinal wave numbers are
\begin{align}
    k_{e,x}(E) &= \sqrt{\frac{2m(\mu_\uparrow + E)}{\hbar^2} - (k_y + \alpha_y)^2}, \label{eq:kex}\\
    k_{h,x}(E) &= \sqrt{\frac{2m(\mu_\uparrow - E)}{\hbar^2} - (k_y - \alpha_y)^2}. \label{eq:khx}
\end{align}
We assume that $k_{e,x}$ and $k_{h,x}$ are real and positive. The corresponding longitudinal momenta are $k_x = \pm k_{e,x} - \alpha_x$ for electrons and $k_x = \pm k_{h,x} + \alpha_x$ for holes. 

The group velocities are $v_x^e = \frac{\hbar}{m}(k_x + \alpha_x)$ for electrons and $v_x^h = -\frac{\hbar}{m}(k_x - \alpha_x)$ for holes. The right-going ($+$) and left-going ($-$) wave functions are
\begin{align}
    \psi_{N,e}^\pm(x) &= \begin{pmatrix} 1 \\ 0 \end{pmatrix} e^{i(\pm k_{e,x} - \alpha_x)x}, \label{eq:psi_Ne}\\
    \psi_{N,h}^\pm(x) &= \begin{pmatrix} 0 \\ 1 \end{pmatrix} e^{i(\mp k_{h,x} + \alpha_x)x}. \label{eq:psi_Nh}
\end{align}
The total wave function in the central region is then
\begin{equation}
\begin{split}
    \Psi_N(x,y) = & \left[ a_3 \psi_{N,e}^+(x) + a_4 \psi_{N,e}^-(x) \right. \\
    & \left. + a_5 \psi_{N,h}^-(x) + a_6 \psi_{N,h}^+(x) \right] e^{ik_y y},
\end{split}
\label{eq:PsiN}
\end{equation}
where $a_3, \dots, a_6$ are unknown wave amplitudes.

\subsubsection{Left superconductor ($x < 0$)}

In the left lead, subgap states decay as $x \to -\infty$. We define the Andreev phase $\gamma$ and the decay constant $\kappa$,
\begin{equation}
    e^{i\gamma} = \frac{E + i\sqrt{\Delta_+^2 - E^2}}{\Delta_+}, \qquad \kappa = \frac{\sqrt{\Delta_+^2 - E^2}}{\hbar v_x^S},
    \label{eq:gamma_kappa}
\end{equation}
with $\cos\gamma = E/\Delta_+$ and $\sin\gamma = \sqrt{1 - (E/\Delta_+)^2} > 0$. 

The decaying electron-like and hole-like wave functions are,
\begin{align}
    \psi_{L,e}(x) &= \begin{pmatrix} -e^{i\gamma} e^{i\phi_L} \\ 1 \end{pmatrix} e^{-ik_x^S x + \kappa x}, \label{eq:psi_Le}\\
    \psi_{L,h}(x) &= \begin{pmatrix} e^{-i\gamma} e^{i\phi_L} \\ 1 \end{pmatrix} e^{ik_x^S x + \kappa x}. \label{eq:psi_Lh}
\end{align}
The minus sign in the upper component of $\psi_{L,e}$ comes from the odd parity of the pair potential, $\Delta(-k_x^S) = -\Delta_+ e^{i\phi_L}$. The total wave function in the left lead is
\begin{equation}
    \Psi_L^S(x,y) = \left[ a_1 \psi_{L,e}(x) + a_2 \psi_{L,h}(x) \right] e^{ik_y y}.
    \label{eq:PsiL}
\end{equation}

\subsubsection{Right superconductor ($x > L$)}

In the right lead, subgap states decay as $x \to +\infty$. The decaying wave functions are
\begin{align}
    \psi_{R,e}(x) &= \begin{pmatrix} e^{i\gamma} e^{i\phi_R} \\ 1 \end{pmatrix} e^{ik_x^S (x-L) - \kappa(x-L)}, \label{eq:psi_Re}\\
    \psi_{R,h}(x) &= \begin{pmatrix} -e^{-i\gamma} e^{i\phi_R} \\ 1 \end{pmatrix} e^{-ik_x^S (x-L) - \kappa(x-L)}. \label{eq:psi_Rh}
\end{align}
The total wave function in the right lead is
\begin{equation}
    \Psi_R^S(x,y) = \left[ a_7 \psi_{R,e}(x) + a_8 \psi_{R,h}(x) \right] e^{ik_y y}.
    \label{eq:PsiR}
\end{equation}

\subsection{Boundary Conditions and Bound-State Spectrum}

Because $\alpha_x$ and $\Delta(k_x)$ change across the interfaces, the momentum operator $k_x = -i\partial_x$ is written in symmetric form: $\alpha_x(x)k_x \to \frac{1}{2}[\alpha_x(x)k_x + k_x\alpha_x(x)]$. Integrating the BdG equation across $x = 0$ and $x = L$ gives the boundary conditions \cite{maeda2024},
\begin{align}
    \Psi_L^S(0,y) &= \Psi_N(0,y), & \check{v}_x^S \Psi_L^S(0,y) &= \check{v}_x^N \Psi_N(0,y), \label{eq:bc0}\\
    \Psi_N(L,y) &= \Psi_R^S(L,y), & \check{v}_x^N \Psi_N(L,y) &= \check{v}_x^S \Psi_R^S(L,y), \label{eq:bcL}
\end{align}
where the velocity operators are $\check{v}_x = \hbar^{-1}\partial\mathcal{H}_{\mathrm{BdG},\uparrow}/\partial k_x$,
\begin{equation}
    \check{v}_x^N = \frac{\hbar}{m}
    \begin{pmatrix}
        k_x + \alpha_x & 0 \\
        0 & -k_x + \alpha_x
    \end{pmatrix},
    \quad
    \check{v}_x^S \simeq \frac{\hbar k_x}{m}
    \begin{pmatrix}
        1 & 0 \\
        0 & -1
    \end{pmatrix}.
    \label{eq:vx_operators}
\end{equation}
In $\check{v}_x^S$, we drop the small pairing terms of order $\Delta_0/E_F \ll 1$.

Eqs. ~\eqref{eq:bc0} and \eqref{eq:bcL} form an $8 \times 8$ linear system $M \mathbf{a} = 0$ for the amplitude vector $\mathbf{a} = (a_1, \dots, a_8)^T$. The explicit matrix $M$ is given in Appendix~\ref{app:bdg_matrix}.

We now take the short-junction limit, $L \ll \hbar v_F / \Delta_0$, where the energy dependence of $k_{e,x}(E)$ and $k_{h,x}(E)$ can be neglected. We replace them by their zero-energy values,
\begin{equation}
    k_e = \sqrt{\frac{2m\mu_\uparrow}{\hbar^2} - (k_y + \alpha_y)^2}, \quad
    k_h = \sqrt{\frac{2m\mu_\uparrow}{\hbar^2} - (k_y - \alpha_y)^2},
    \label{eq:ke_kh}
\end{equation}
and define the velocity ratios $u_e = k_e/k_x^S$ and $u_h = k_h/k_x^S$. 

Setting $\det M = 0$ yields the unsquared secular equation for the subgap energy $E$,
\begin{equation}
    a\left(\frac{E}{\Delta_+}\right)^2 - d(\delta\phi) = b\left(\frac{E}{\Delta_+}\right)\sqrt{1 - \left(\frac{E}{\Delta_+}\right)^2},
    \label{eq:secular_exact}
\end{equation}
with coefficients
\begin{align}
    a = & \, 4\cos(k_e L)\cos(k_h L) \nonumber \\
        & + \frac{(u_e^2 + 1)(u_h^2 + 1)}{u_e u_h}\sin(k_e L)\sin(k_h L), \label{eq:coeff_a}\\[4pt]
    b = & \, 2\frac{u_h^2 + 1}{u_h}\cos(k_e L)\sin(k_h L) \nonumber \\
        & - 2\frac{u_e^2 + 1}{u_e}\sin(k_e L)\cos(k_h L), \label{eq:coeff_b}\\[4pt]
    d(\delta\phi) = & \, B + 2\cos(\delta\phi + 2\alpha_x L), \label{eq:coeff_d}
\end{align}
where
\begin{equation}
\begin{split}
    B = & \, 2\cos(k_e L)\cos(k_h L) \\
        & + \left(\frac{u_e}{u_h} + \frac{u_h}{u_e}\right)\sin(k_e L)\sin(k_h L).
\end{split}
\label{eq:coeff_B}
\end{equation}

Under transverse momentum inversion $k_y \to -k_y$, we have $k_e \leftrightarrow k_h$ and $u_e \leftrightarrow u_h$. This leaves $a$, $d$, and $B$ unchanged, while reversing the sign of $b$,
\begin{equation}
    a(-k_y) = a(k_y), \quad d(-k_y) = d(k_y), \quad b(-k_y) = -b(k_y).
    \label{eq:PHS_ky}
\end{equation}
Therefore, Eq.~\eqref{eq:secular_exact} is invariant under $(E, k_y) \to (-E, -k_y)$, as required by particle--hole symmetry.

Squaring Eq.~\eqref{eq:secular_exact} gives a quadratic equation for $(E/\Delta_+)^2$. The subgap energies for the spin-up channel are
\begin{equation}
    E_\uparrow(k_y, \delta\phi) = s_\uparrow \Delta_+ \sqrt{\frac{2ad + b^2 \pm |b|\sqrt{\mathcal{D}}}{2(a^2 + b^2)}},
    \label{eq:ABS_full}
\end{equation}
where $\mathcal{D} = b^2 + 4d(\delta\phi)[a - d(\delta\phi)]$, and the physical sign $s_\uparrow = \operatorname{sgn}(E_\uparrow)$ is determined by the unsquared Eq. ~\eqref{eq:secular_exact},
\begin{equation}
    s_\uparrow = \operatorname{sgn}\!\left[\frac{a(|E_\uparrow|/\Delta_+)^2 - d(\delta\phi)}{b}\right] \qquad (b \neq 0).
    \label{eq:sign_rule}
\end{equation}
The two choices of sign $(\pm)$ in Eq.~\eqref{eq:ABS_full} give the two physical subgap branches (one occupied and one empty). When $b \neq 0$, these two states have different absolute energies ($|E_+| \neq |E_-|$). Eq.~\eqref{eq:sign_rule} uniquely sets the sign $s_\uparrow$ for each branch, ensuring that each channel hosts exactly one positive-energy and one negative-energy Andreev bound state. 

In the symmetric limit $b = 0$ (such as $\alpha_y = 0$ or $k_y = 0$), Eq.~\eqref{eq:ABS_full} simplifies to $E_\uparrow = \pm\Delta_+\sqrt{d(\delta\phi)/a}$. The spin-down spectrum $E_\downarrow(k_y, \delta\phi)$ is obtained using the replacement in Eq.~\eqref{eq:spin_map}, which reverses the phase shift to $\delta\phi - 2\alpha_x L$.
\section{Results and Discussion}
\label{sec:results}

Before discussing the transport properties, we define the zero-temperature charge and spin supercurrents from the occupied ($E_{\sigma,n} < 0$) Andreev bound states. For a junction of width $W$, summing over all propagating channels $|k_y| < k_F$ gives the spin-resolved supercurrent \cite{Beenakker1991PRL}, 
\begin{equation}
    I_\sigma(\delta\phi) = \frac{e}{\hbar}\frac{W}{2\pi}\int_{-k_F}^{k_F} dk_y \sum_{E_{\sigma,n}<0} \frac{\partial E_{\sigma,n}(k_y,\delta\phi)}{\partial\delta\phi},
    \label{eq:I_spin_def}
\end{equation}
where $e > 0$ is the elementary charge. The total charge supercurrent $I(\delta\phi)$ and spin supercurrent $I_s(\delta\phi)$ are
\begin{align}
    I(\delta\phi) &= I_\uparrow(\delta\phi) + I_\downarrow(\delta\phi), \label{eq:I_charge_def} \\[4pt]
    I_s(\delta\phi) &= \frac{\hbar}{2e}\left[I_\uparrow(\delta\phi) - I_\downarrow(\delta\phi)\right]. \label{eq:I_spin_total_def}
\end{align}
In the following, currents are expressed in units of $I_0 = W e \Delta_0 k_F / (2\pi\hbar)$, and energies are normalized to the Fermi energy $E_F = \mu$.

\subsection{Josephson Diode Effect}
\label{subsec:JDE}

The JDE occurs when the forward and backward critical currents are unequal, $|I_c^+| \neq |I_c^-|$, where $I_c^+ = \max_{\delta\phi} I(\delta\phi)$ and $I_c^- = |\min_{\delta\phi} I(\delta\phi)|$. The diode efficiency is defined as \cite{davydova2022}, 
\begin{equation}
    \eta = \frac{I_c^+ - I_c^-}{I_c^+ + I_c^-}.
    \label{eq:eta_def}
\end{equation}
In this subsection, our primary goal is to show that tuning the junction parameters produces a robust diode efficiency of $\eta \simeq 20\%$.

\subsubsection{Harmonic Expansion in the Deep-Subgap Regime}
\label{subsubsec:harmonics}

To understand how nonreciprocity arises, we analyze the deep-subgap limit, $|E| \ll \Delta_+$, where $\sqrt{1 - (E/\Delta_+)^2} \simeq 1$. In this limit, the secular Eq.~\eqref{eq:secular_exact} simplifies to a quadratic equation for the subgap energy of each spin channel $\sigma \in \{\uparrow, \downarrow\}$,
\begin{equation}
    a_\sigma\left(\frac{E}{\Delta_+}\right)^2 - b_\sigma\left(\frac{E}{\Delta_+}\right) - d_\sigma(\delta\phi) \simeq 0.
    \label{eq:quadratic_subgap}
\end{equation}
For short junctions ($a_\sigma > 0$), the occupied negative-energy state is
\begin{equation}
    E_{\sigma,-}(k_y,\delta\phi) \simeq \frac{\Delta_+}{2a_\sigma}\left[ b_\sigma - \sqrt{b_\sigma^2 + 4a_\sigma d_\sigma(\delta\phi)} \right].
    \label{eq:E_subgap_neg}
\end{equation}
Differentiating Eq.~\eqref{eq:E_subgap_neg} with respect to $\delta\phi$ gives the single-channel supercurrent,
\begin{equation}
    \frac{\partial E_{\sigma,-}}{\partial\delta\phi} \simeq -\frac{\Delta_+ d_\sigma'(\delta\phi)}{\sqrt{b_\sigma^2 + 4a_\sigma d_\sigma(\delta\phi)}}.
    \label{eq:dE_dphi}
\end{equation}

Recall that $d_{\uparrow(\downarrow)}(\delta\phi) = B_{\uparrow(\downarrow)} + 2\cos(\delta\phi \pm 2\alpha_x L)$, where the upper (lower) sign corresponds to spin $\uparrow(\downarrow)$. When $8a_\sigma / (b_\sigma^2 + 4a_\sigma B_\sigma) \ll 1$, expanding the square root in Eq.~\eqref{eq:dE_dphi} to first order yields a two-harmonic current for each spin channel,
\begin{equation}
\begin{split}
    I_{\uparrow(\downarrow)}(\delta\phi) \simeq & \; I_{1,\uparrow(\downarrow)} \sin(\delta\phi \pm 2\alpha_x L) \\
    & - I_{2,\uparrow(\downarrow)} \sin[2(\delta\phi \pm 2\alpha_x L)],
\end{split}
\label{eq:I_sigma_two_harmonics}
\end{equation}
where $I_{1,\sigma} > 0$ and $I_{2,\sigma} > 0$ are the channel-integrated first- and second-harmonic amplitudes for spin $\sigma$.

Using trigonometric identities to expand the phase terms in Eq.~\eqref{eq:I_sigma_two_harmonics} and summing both spin channels, $I(\delta\phi) = I_\uparrow(\delta\phi) + I_\downarrow(\delta\phi)$, we find the total current--phase relation,
\begin{equation}
\begin{split}
    I(\delta\phi) \simeq & \; C_1 \sin\delta\phi + C_2 \sin(2\delta\phi) \\
    & + D_1 \cos\delta\phi + D_2 \cos(2\delta\phi).
\end{split}
\label{eq:golden_JDE}
\end{equation}
Here, the conventional odd-in-phase coefficients are
\begin{align}
    C_1 &= (I_{1,\uparrow} + I_{1,\downarrow})\cos(2\alpha_x L), \label{eq:C1} \\
    C_2 &= -(I_{2,\uparrow} + I_{2,\downarrow})\cos(4\alpha_x L), \label{eq:C2}
\end{align}
and the anomalous even-in-phase coefficients are
\begin{align}
    D_1 &= (I_{1,\uparrow} - I_{1,\downarrow})\sin(2\alpha_x L), \label{eq:D1} \\
    D_2 &= -(I_{2,\uparrow} - I_{2,\downarrow})\sin(4\alpha_x L). \label{eq:D2}
\end{align}

Eq.~\eqref{eq:golden_JDE} reveals the physical requirements for the JDE,
\begin{enumerate}
    \item \emph{Finite longitudinal shift ($\alpha_x \neq 0$):} A finite $\alpha_x$ imprints opposite phase shifts $\pm 2\alpha_x L$ on the two spin sectors, generating the anomalous cosine terms through $\sin(2\alpha_x L)$ and $\sin(4\alpha_x L)$. If $\alpha_x = 0$, both $D_1$ and $D_2$ vanish identically, and current reciprocity is preserved.
    \item \emph{Broken effective time-reversal symmetry ($m_0 \neq 0$):} If $m_0 = 0$, both spin subbands have equal chemical potentials ($\mu_\uparrow = \mu_\downarrow$), yielding identical harmonic weights ($I_{1,\uparrow} = I_{1,\downarrow}$ and $I_{2,\uparrow} = I_{2,\downarrow}$). This cancels the cosine coefficients ($D_1 = D_2 = 0$). Applying a Zeeman field $m_0 \neq 0$ creates an amplitude imbalance between the two spins, activating $D_1$ and $D_2$.
    \item \emph{Harmonic interference:} Nonreciprocity ($I_c^+ \neq I_c^-$) requires the simultaneous presence of an anomalous cosine term ($D_1$ or $D_2$) and a second-harmonic term ($C_2$ or $D_2$).
\end{enumerate}

Eq.~\eqref{eq:golden_JDE} also explains why the diode effect vanishes and reverses polarity across $2\alpha_x L = \pi/2$. At this offset, $\cos(2\alpha_x L) = 0$ and $\sin(4\alpha_x L) = 0$, so $C_1 = 0$ and $D_2 = 0$. The current then satisfies $I(\pi - \delta\phi) = -I(\delta\phi)$, enforcing $I_c^+ = I_c^-$ and $\eta = 0$.

\begin{figure}[t]
    \centering
    \includegraphics[width=\columnwidth]{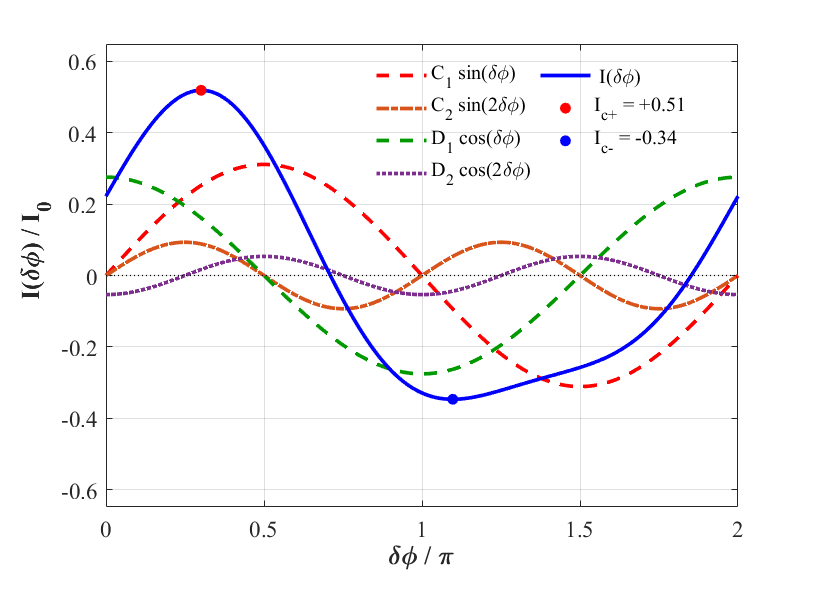}
    \caption{(Color online) Analytical current--phase relation and its Fourier harmonic decomposition from Eq.~\eqref{eq:golden_JDE} for $\alpha_y/k_F = 0.6$, $k_F L = 1.1$, $\Delta_0/E_F = 0.1$, $m_0/E_F = 0.80$, and $\alpha_x/k_F = 0.50$. The curves display the odd-in-phase harmonics $C_1\sin\delta\phi$ (red dashed) and $C_2\sin(2\delta\phi)$ (orange dash-dotted), the anomalous even-in-phase harmonics $D_1\cos\delta\phi$ (green dashed) and $D_2\cos(2\delta\phi)$ (purple dotted), and the total supercurrent $I(\delta\phi)$ (solid blue line). Constructive interference near $\delta\phi \approx 0.30\pi$ and destructive interference near $\delta\phi \approx 1.10\pi$ yield an efficiency of $\eta \simeq 20\%$.}
    \label{fig:jde_harmonics}
\end{figure}

Figure~\ref{fig:jde_harmonics} illustrates the resulting harmonic decomposition of the current--phase relation. In the forward-current cycle (near $\delta\phi \approx 0.30\pi$), all four harmonic contributions are positive and reinforce one another constructively, significantly boosting the forward critical current $I_c^+$. In contrast, in the backward-current cycle (near $\delta\phi \approx 1.10\pi$), the second-harmonic component $C_2\sin(2\delta\phi)$ remains positive and partially cancels the negative first-harmonic terms. This destructive interference suppresses the backward critical current $I_c^-$. The resulting asymmetry produces a sizable diode efficiency of $\eta \simeq 20\%$.

\subsubsection{Full Numerical Results for Diode Efficiency}
\label{subsubsec:efficiency}

When bound states approach the superconducting gap edge ($|E| \to \Delta_+$), higher-order harmonics become active, and the deep-subgap expansion is no longer exact. To obtain the nonreciprocal transport across all harmonics, we solve the secular Eq.~\eqref{eq:secular_exact} numerically and integrate Eq.~\eqref{eq:I_spin_def} over all occupied states and propagating channels.

\begin{figure}[t]
    \centering
    \includegraphics[width=\columnwidth]{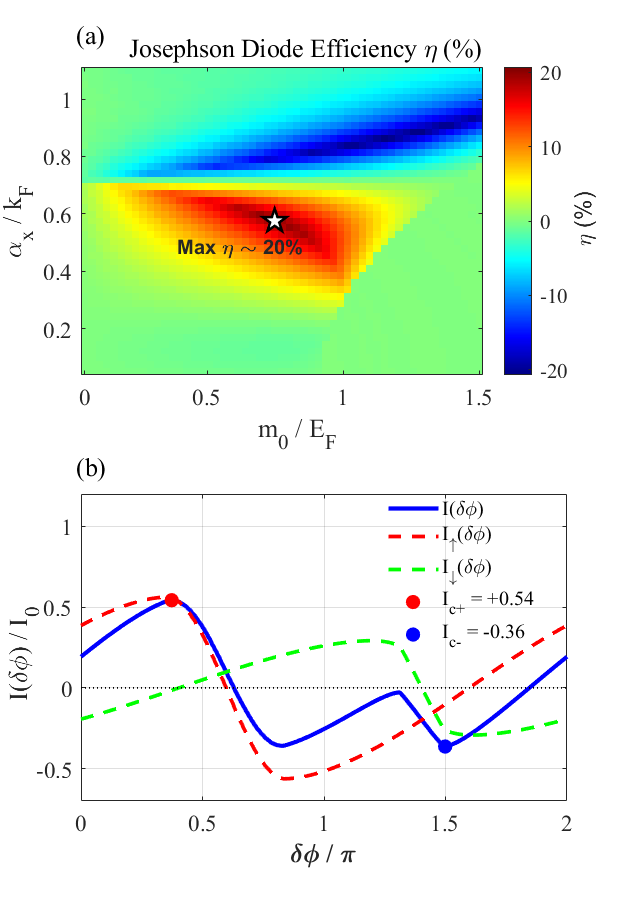}
    \caption{(Color online) Full numerical evaluation of the Josephson diode effect for $\alpha_y/k_F = 0.6$, $k_F L = 1.1$, and $\Delta_0/E_F = 0.1$. 
    (a) Diode efficiency $\eta$ as a function of Zeeman field $m_0/E_F$ and longitudinal shift $\alpha_x/k_F$. A sharp polarity reversal occurs along $2\alpha_x L = \pi/2$ ($\alpha_x/k_F \simeq 0.71$). A positive rectification lobe reaches $\eta \simeq 20\%$ at $(m_0/E_F, \alpha_x/k_F) = (0.75, 0.58)$ (white star), while a negative lobe reaches nearly $-20\%$. Along the diagonal boundary on the right, depletion of the minority spin-down band extinguishes the diode effect. 
    (b) Spin-resolved currents $I_\uparrow$ (red dashed), $I_\downarrow$ (green dashed), and total supercurrent $I = I_\uparrow + I_\downarrow$ (solid blue line) at the optimal operating point $(m_0/E_F = 0.75, \alpha_x/k_F = 0.58)$, exhibiting critical currents $I_c^+ = 0.54\,I_0$ and $I_c^- = 0.36\,I_0$ ($\eta \simeq 20\%$).}
    \label{fig:jde_full}
\end{figure}

Figure~\ref{fig:jde_full}(a) shows the calculated diode efficiency $\eta$ in the $(m_0/E_F, \alpha_x/k_F)$ plane. Consistent with our analytical criteria, $\eta$ vanishes whenever $\alpha_x \to 0$ or $m_0 \to 0$, confirming that both ingredients are indispensable. 

The efficiency map features two broad rectification lobes of opposite sign, separated by the reversal line $2\alpha_x L = \pi/2$ ($\alpha_x/k_F \simeq 0.71$). In the lower lobe, the efficiency reaches $\eta \simeq 20\%$ around $(m_0/E_F, \alpha_x/k_F) = (0.75, 0.58)$ (marked by the white star). In the upper lobe ($\alpha_x/k_F > 0.71$), the efficiency reverses sign and reaches nearly $-20\%$.

A notable feature in Fig.~\ref{fig:jde_full}(a) is the sharp diagonal cutoff on the right, beyond which $\eta$ drops abruptly to zero. This boundary corresponds to the threshold where the Zeeman field completely empties the minority spin-down band of propagating modes ($I_\downarrow = 0$). In this half-metallic regime, only the spin-up channel conducts. Because each individual spin channel satisfies $I_{\uparrow(\downarrow)}(-\delta\phi \mp 2\alpha_x L) = -I_{\uparrow(\downarrow)}(\delta\phi \pm 2\alpha_x L)$, its forward and backward critical currents are inherently symmetric. Consequently, a single spin channel cannot produce a diode effect; two-spin interference is essential.

Figure~\ref{fig:jde_full}(b) presents the spin-resolved and total current--phase relations at the optimal point $(m_0/E_F = 0.75, \alpha_x/k_F = 0.58)$. While each spin channel is individually symmetric about its own shifted phase origin, their unequal amplitudes and phase offsets superpose to generate a strongly skewed total current $I(\delta\phi)$. The forward critical current reaches $I_c^+ = 0.54\,I_0$, whereas the backward critical current is limited to $I_c^- = 0.36\,I_0$. This demonstrates that an efficiency of $\eta \simeq 20\%$ is readily achievable without requiring external Rashba spin-orbit coupling.
It is instructive to contrast this charge diode mechanism with other recent proposals based on $p$-wave magnets.

It is useful to compare our setup with other recent works using $p$-wave magnets. In two-terminal $s$-wave junctions~\cite{Yang2026EPL}, time-reversal symmetry at zero magnetic field ensures reciprocal transport, so the JDE vanishes. Generating a diode effect in that system requires an external field together with interfacial Rashba spin-orbit coupling to mix opposite spins. In four-terminal setups, a JDE can be achieved, but it requires controlling multiple phase differences across mixed singlet and triplet leads~\cite{Sharma2026PRB}. In contrast, our platform achieves a robust JDE in a simple two-terminal junction without any spin-orbit coupling or complex wiring. Here, nonreciprocal transport arises directly from the momentum shift $\alpha_x$ and the Zeeman-induced imbalance between the two intrinsic equal-spin triplet channels.

\subsection{$4\pi$-Periodic Pure Spin Supercurrent Regime}
\label{subsec:pure_spin}

We now investigate the high-symmetry regime where both the Zeeman field and the transverse $p$-wave shift are set to zero ($m_0 = 0$ and $\alpha_y = 0$), while keeping a finite longitudinal shift $\alpha_x \neq 0$. 

In this limit, effective time-reversal symmetry is restored ($\mu_\uparrow = \mu_\downarrow = \mu + \hbar^2\alpha_x^2/2m$), and the electron and hole longitudinal wave numbers in each channel coincide,
\begin{equation}
    k_e = k_h \equiv k = \sqrt{\frac{2m\mu_\uparrow}{\hbar^2} - k_y^2}.
    \label{eq:k_symmetric}
\end{equation}
Consequently, the velocity ratios are equal, $u_e = u_h = u \equiv k/k_x^S$. This brings two major simplifications to the secular coefficients in Eqs.~\eqref{eq:coeff_a}--\eqref{eq:coeff_B},
\begin{enumerate}
    \item The odd-in-energy coefficient vanishes identically: $b = 0$.
    \item The phase-independent parameter simplifies to $B = 2$ for all propagating channels $|k_y| < k_F$.
\end{enumerate}

With $b = 0$ and $B = 2$, the secular Eq.~\eqref{eq:secular_exact} simplifies to
\begin{equation}
    E_{\uparrow(\downarrow)}(k_y, \delta\phi) = \pm \Delta_+ \sqrt{T(k_y)} \left|\cos\left(\frac{\delta\phi}{2} \pm \alpha_x L\right)\right|,
    \label{eq:ABS_pure_spin}
\end{equation}
where the upper (lower) sign corresponds to spin $\uparrow(\downarrow)$, and
\begin{equation}
    T(k_y) = \frac{4u^2}{4u^2 + (1 - u^2)^2 \sin^2(kL)}
    \label{eq:T_ky}
\end{equation}
is the channel-resolved normal transmission probability.

Normal reflection at the interfaces ($T(k_y) < 1$ due to velocity mismatch $k \neq k_x^S$) only renormalizes the bound-state amplitude by $\sqrt{T(k_y)}$. The zero-energy crossings at $\delta\phi/2 \pm \alpha_x L = \pi/2 \pmod\pi$ remain protected by fermion parity \cite{fu2009,Salehi2016SR}. 

Under fermion-parity conservation, the quasiparticle evolves continuously along a single $4\pi$-periodic Majorana branch,
\begin{equation}
    E_{\uparrow(\downarrow),-}^{(4\pi)}(k_y, \delta\phi) = -\Delta_+ \sqrt{T(k_y)} \cos\left(\frac{\delta\phi}{2} \pm \alpha_x L\right).
    \label{eq:E_4pi_branch}
\end{equation}
Substituting Eq.~\eqref{eq:E_4pi_branch} into the current formula~\eqref{eq:I_spin_def} yields the $4\pi$-periodic spin-resolved supercurrents,
\begin{equation}
    I_{\uparrow(\downarrow)}(\delta\phi) = I_{4\pi}(\alpha_x) \sin\left(\frac{\delta\phi}{2} \pm \alpha_x L\right),
    \label{eq:I_spin_4pi}
\end{equation}
where the channel-integrated current amplitude is
\begin{equation}
    I_{4\pi}(\alpha_x) = \frac{e}{\hbar} \frac{W}{2\pi} \int_{-k_F}^{k_F} dk_y \, \frac{\Delta_+(k_y)\sqrt{T(k_y)}}{2}.
    \label{eq:I_4pi_amplitude}
\end{equation}

Because $m_0 = 0$ guarantees equal current amplitudes in both spin channels, current reciprocity is preserved and the diode effect vanishes ($I_c^+ = I_c^-$). Using Eqs.~\eqref{eq:I_charge_def} and \eqref{eq:I_spin_total_def}, the total charge and spin supercurrents are
\begin{align}
    I(\delta\phi) &= 2 I_{4\pi}(\alpha_x) \cos(\alpha_x L) \sin\left(\frac{\delta\phi}{2}\right), \label{eq:I_charge_4pi} \\[4pt]
    I_s(\delta\phi) &= \frac{\hbar}{e} I_{4\pi}(\alpha_x) \sin(\alpha_x L) \cos\left(\frac{\delta\phi}{2}\right). \label{eq:I_spin_total_4pi}
\end{align}

Eqs. ~\eqref{eq:I_charge_4pi} and \eqref{eq:I_spin_total_4pi} demonstrate an effective mechanism for creating a dissipationless pure spin supercurrent. The longitudinal shift $\alpha_x$ imprints opposite phase shifts $\pm \alpha_x L$ onto the two spin sectors. 
\begin{itemize}
    \item When $\alpha_x = 0$, both spin channels carry identical currents ($I_\uparrow = I_\downarrow$). The junction carries a maximum $4\pi$-periodic charge supercurrent, while the net spin current vanishes identically ($I_s = 0$).
    \item As $\alpha_x L$ increases toward $\pi/2$, the two spin currents shift out of phase. This suppresses the charge current $I(\delta\phi)$ while amplifying the spin current $I_s(\delta\phi)$.
    \item At the tuning condition,
    \begin{equation}
        \alpha_x L = \frac{\pi}{2} \qquad \left(\alpha_x = \frac{\pi}{2L}\right),
        \label{eq:pure_spin_condition}
    \end{equation}
    we have $\cos(\alpha_x L) = 0$ and $\sin(\alpha_x L) = 1$. The two spin channels are in exact antiphase, $I_\uparrow(\delta\phi) = -I_\downarrow(\delta\phi)$, for every value of $\delta\phi$.
\end{itemize}
Consequently, net charge transport is completely blocked ($I = 0$ for all $\delta\phi$), while a maximal $4\pi$-periodic pure spin supercurrent,
\begin{equation}
    I_s(\delta\phi) = \frac{\hbar}{e} I_{4\pi}(\alpha_x) \cos\left(\frac{\delta\phi}{2}\right),
    \label{eq:pure_spin_max}
\end{equation}
flows across the junction without dissipation.

\begin{figure}[t]
    \centering
    \includegraphics[width=\columnwidth]{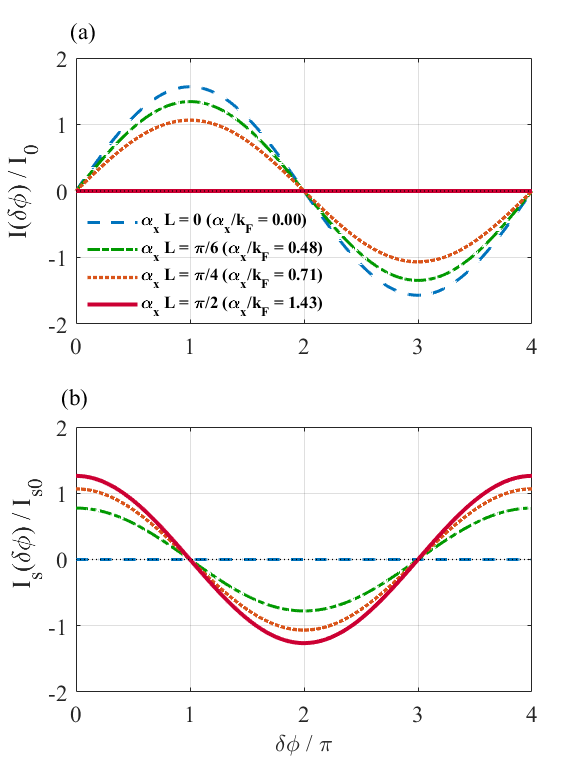}
    \caption{(Color online) Crossover from a pure charge supercurrent to a pure spin supercurrent in the symmetric $4\pi$-periodic regime ($m_0 = 0$, $\alpha_y = 0$) over a full $4\pi$ phase period for $k_F L = 1.1$ and $\Delta_0/E_F = 0.1$. 
    (a) Total charge supercurrent $I(\delta\phi)/I_0$ and (b) spin supercurrent $I_s(\delta\phi)/I_{s0}$, where $I_{s0} = (\hbar/2e)I_0$, plotted for several values of $\alpha_x L$. At $\alpha_x = 0$, the supercurrent is purely charge-like ($I_s = 0$). Tuning to $\alpha_x L = \pi/2$ ($\alpha_x/k_F \simeq 1.43$) places the spin channels in exact antiphase ($I_\uparrow = -I_\downarrow$), completely extinguishing net charge transport while maximizing the pure spin supercurrent.}
    \label{fig:pure_spin}
\end{figure}

Figure~\ref{fig:pure_spin} illustrates this crossover over a complete $4\pi$ phase period for $k_F L = 1.1$, $\Delta_0/E_F = 0.1$, $m_0 = 0$, and $\alpha_y = 0$. As $\alpha_x L$ increases from $0$ to $\pi/2$ ($\alpha_x/k_F$ from $0$ to $\simeq 1.43$), the charge supercurrent in Fig.~\ref{fig:pure_spin}(a) decreases monotonically and vanishes across the entire $4\pi$ cycle at $\alpha_x L = \pi/2$. Meanwhile, the spin supercurrent in Fig.~\ref{fig:pure_spin}(b) grows from zero to its maximum amplitude. Because the normal transmission $T(k_y)$ depends weakly on $\alpha_x$ through the kinetic shift in $\mu_\uparrow$, the overall amplitude $I_{4\pi}(\alpha_x)$ varies slightly with $\alpha_x$, but the complete cancellation of the charge current at $\alpha_x L = \pi/2$ remains exact.

This mechanism of pure spin supercurrent generation differs fundamentally from recent multi-terminal or $s$-wave hybrid devices. In four-terminal junctions with $p$-wave magnets~\cite{Sharma2026PRB}, generating a pure spin current requires non-local phase control, where the transverse phase difference must be pinned to zero while biasing the longitudinal phase. Similarly, in two-terminal $s$-wave junctions~\cite{Yang2026EPL}, spin currents are conventional $2\pi$-periodic quantities that rely on spin-orbit-assisted proximity effects. In our two-terminal equal-spin $p_x$-wave setup, the pure spin supercurrent is topologically protected by fermion parity and strictly $4\pi$-periodic. No multi-terminal circuitry or spin-orbit coupling is required; tuning the single geometric parameter to $\alpha_x L = \pi/2$ places the two spin channels in exact antiphase, completely blocking charge flow ($I = 0$) while transmitting an unobstructed $4\pi$-periodic pure spin supercurrent.

\subsection{Majorana Bound States, Effective Tunneling Hamiltonian, and Channel-Resolved $\mathbb{Z}_2$ Topology}
\label{subsec:majorana_topology}

To explain the topological origin of the $4\pi$-periodic bound states and understand how the transverse shift $\alpha_y$ affects their protection, we map each decoupled spin sector onto an effective low-energy Majorana tunneling model and calculate its channel-resolved $\mathbb{Z}_2$ topological invariants.

\subsubsection{Bulk Channel-Resolved $\mathbb{Z}_2$ Invariant and Boundary Majorana Modes}

At a fixed transverse momentum $k_y$, the equal-spin $p_x$-wave order parameter $\Delta(k_x) = \Delta_0 (k_x/k_F) e^{i\phi_{L,R}}$ places each spin sector of the superconducting leads in Altland--Zirnbauer symmetry class D \cite{Altland1997PRB,Schnyder1998PRB}. This symmetry class has particle--hole symmetry $\mathcal{P}\mathcal{H}_{\mathrm{BdG},\sigma}(k_x,k_y)\mathcal{P}^{-1} = -\mathcal{H}_{\mathrm{BdG},\sigma}(-k_x,-k_y)$ with $\mathcal{P} = \tau_x\mathcal{K}$. 

Treating $k_y$ as a fixed parameter, each isolated lead behaves like a continuum one-dimensional Kitaev chain with effective longitudinal chemical potential \cite{kitaev2001},
\begin{equation}
    \mu_x^S(k_y) = \mu - \frac{\hbar^2 k_y^2}{2m} = \frac{\hbar^2 (k_x^S)^2}{2m}.
    \label{eq:mu_xS}
\end{equation}
At $k_x = 0$, the $p_x$-wave pairing vanishes, $\Delta(0) = 0$, and the bulk Hamiltonian simplifies to $\mathcal{H}_{\mathrm{BdG},\sigma}(0,k_y) = -\mu_x^S(k_y)\tau_z$. Evaluating Kitaev's bulk $\mathbb{Z}_2$ invariant gives
\begin{equation}
    \nu_\sigma(k_y) = -\mathrm{sgn}\!\left[\mu_x^S(k_y)\right] =
    \begin{cases}
        -1 & \text{(topological), } |k_y| < k_F, \\
        +1 & \text{(trivial), } |k_y| > k_F.
    \end{cases}
    \label{eq:bulk_Z2}
\end{equation}
Therefore, every propagating channel with $|k_y| < k_F$ is in the topologically non-trivial phase. When uncoupled, each channel hosts an unpaired Majorana zero mode (MZM) at $x = 0$ and another at $x = L$.

As shown in Appendix~\ref{app:majorana_derivation}, solving the zero-energy BdG equation in the left lead ($x \le 0$) and right lead ($x \ge L$) yields self-conjugate Majorana operators $\gamma_{L,\sigma} = \gamma_{L,\sigma}^\dagger$ and $\gamma_{R,\sigma} = \gamma_{R,\sigma}^\dagger$. These operators satisfy the Clifford algebra $\{\gamma_{a,\sigma}, \gamma_{b,\sigma'}\} = 2\delta_{ab}\delta_{\sigma\sigma'}$, with decay length $\xi_0 = \hbar^2 k_x^S / (m\Delta_+)$.

\subsubsection{Effective Low-Energy Majorana Hamiltonian}

When the two leads are coupled across the central $p$-wave magnet in the symmetric limit $\alpha_y = 0$, the longitudinal shift $\alpha_x$ acts like a spin-dependent vector potential $(\hat{k}_x \pm \alpha_x)^2/(2m)$, where the upper (lower) sign corresponds to spin $\uparrow(\downarrow)$. 

We can remove this vector potential using the gauge transformation $U_\sigma(x) = \mathrm{diag}(e^{\mp i\alpha_x x}, e^{\pm i\alpha_x x})$. This gauge transformation shifts the effective phase difference across the junction to $\delta\phi \pm 2\alpha_x L$ (see Appendix~\ref{app:majorana_derivation}).

Projecting the system onto the low-energy subspace of the Majorana modes $(\gamma_{L,\sigma}, \gamma_{R,\sigma})$, particle--hole symmetry forbids diagonal terms, leaving only the hybridization term,
\begin{equation}
    \hat{H}_{\mathrm{eff}}^{(\sigma)}(k_y) = i\,E_{M,\sigma}(k_y,\delta\phi)\,\gamma_{L,\sigma}\gamma_{R,\sigma},
    \label{eq:H_eff_Majorana}
\end{equation}
where the phase-dependent coupling amplitude is
\begin{equation}
    E_{M,\sigma}(k_y,\delta\phi) = \Delta_+(k_y)\sqrt{T(k_y)}\cos\!\left(\frac{\delta\phi}{2} \pm \alpha_x L\right).
    \label{eq:E_M_coupling}
\end{equation}
Here, $T(k_y)$ is the normal-state transmission probability defined in Eq.~\eqref{eq:T_ky}.

We can combine the two real Majorana operators into a single complex Dirac fermion,
\begin{equation}
    f_\sigma = \frac{\gamma_{L,\sigma} + i\gamma_{R,\sigma}}{2},
    \label{eq:Dirac_fermion}
\end{equation}
with occupation number $n_\sigma = f_\sigma^\dagger f_\sigma \in \{0,1\}$. Using the relation $i\gamma_{L,\sigma}\gamma_{R,\sigma} = 2n_\sigma - 1$, Eq.~\eqref{eq:H_eff_Majorana} becomes diagonal,
\begin{equation}
    \hat{H}_{\mathrm{eff}}^{(\sigma)}(k_y) = \Delta_+(k_y)\sqrt{T(k_y)}\cos\!\left(\frac{\delta\phi}{2} \pm \alpha_x L\right)(2n_\sigma - 1).
    \label{eq:H_eff_diag}
\end{equation}
The two fermion-parity states ($n_\sigma = 0, 1$) reproduce the $4\pi$-periodic bound-state branches $E_{\sigma,\pm}(k_y,\delta\phi) = \pm E_{M,\sigma}(k_y,\delta\phi)$ obtained earlier from the scattering matrix in Eq.~\eqref{eq:ABS_pure_spin}.

\subsubsection{Junction Pfaffian Invariant, Spin-Parity Phase Diagram, and Gap Opening at $\alpha_y \neq 0$}

In the Majorana basis $\Gamma_\sigma = (\gamma_{L,\sigma},\gamma_{R,\sigma})^T$, we can write the effective Hamiltonian as $\hat{H}_{\mathrm{eff}}^{(\sigma)} = \frac{i}{4}\Gamma_\sigma^T A_\sigma \Gamma_\sigma$, where the real antisymmetric matrix is $A_\sigma = 2E_{M,\sigma}(i\sigma_y)$. The Pfaffian of this matrix is $\mathrm{Pf}[A_\sigma] = 2E_{M,\sigma}$. 

The junction fermion-parity $\mathbb{Z}_2$ invariant for spin $\sigma$ is then
\begin{equation}
    \mathcal{Q}_\sigma(\delta\phi) = \mathrm{sgn}\!\left(\mathrm{Pf}[A_\sigma]\right) = \mathrm{sgn}\!\left[\cos\!\left(\frac{\delta\phi}{2} \pm \alpha_x L\right)\right].
    \label{eq:Q_spin}
\end{equation}
A change in the sign of $\mathcal{Q}_\sigma$ indicates a fermion-parity switch ($n_\sigma = 0 \leftrightarrow 1$) in the ground state. Because this switch is protected by topology, it is immune to normal reflection ($T < 1$) and occurs strictly when the gap closes at $\delta\phi \pm 2\alpha_x L = (2n+1)\pi$.

Multiplying the invariants of both spin channels defines the total spin-parity invariant of the junction,
\begin{equation}
    \mathcal{Q}_{\mathrm{tot}}(\delta\phi) = \mathcal{Q}_\uparrow \mathcal{Q}_\downarrow = \mathrm{sgn}\!\left[\cos\delta\phi + \cos(2\alpha_x L)\right],
    \label{eq:Q_tot}
\end{equation}
This divides the phase space into two distinct ground-state phases separated by the gap-closing lines $\delta\phi = \pm(\pi - 2\alpha_x L) \pmod{2\pi}$,
\begin{itemize}
    \item \emph{Even spin-parity phase ($\mathcal{Q}_{\mathrm{tot}} = +1$, $\cos\delta\phi + \cos(2\alpha_x L) > 0$):} Both spin sectors have the same fermion parity, $(n_\uparrow,n_\downarrow) = (0,0)$ or $(1,1)$, resulting in zero net ground-state spin ($S_z = 0$).
    \item \emph{Odd spin-parity phase ($\mathcal{Q}_{\mathrm{tot}} = -1$, $\cos\delta\phi + \cos(2\alpha_x L) < 0$):} One spin sector has undergone a parity switch while the other has not, $(n_\uparrow,n_\downarrow) = (1,0)$ or $(0,1)$. This gives the equilibrium ground state a net spin polarization of $S_z = \pm \hbar/2$.
\end{itemize}
Importantly, the tuning condition for pure spin supercurrent, $2\alpha_x L = \pi$ ($\alpha_x L = \pi/2$), gives $\cos(0) + \cos(\pi) = 0$ at $\delta\phi = 0$. This confirms that the pure spin operating point sits directly on the multicritical boundary where both spin channels undergo simultaneous zero-energy crossings.

Finally, we analyze how a finite transverse shift $\alpha_y \neq 0$ affects these crossings. From the secular Eq.~\eqref{eq:secular_exact}, a zero-energy crossing ($E = 0$) requires $d_\sigma(\delta\phi) = 0$, which means
\begin{equation}
    \cos(\delta\phi \pm 2\alpha_x L) = -\frac{B_\sigma(k_y)}{2}.
    \label{eq:gap_closing_general}
\end{equation}
Using Eq.~\eqref{eq:coeff_B}, the parameter $B_\sigma(k_y)$ can be written in the form,
\begin{equation}
\begin{split}
    B_\sigma(k_y) = & \, 2\cos\!\left[(k_e - k_h)L\right] \\
    & + \frac{(u_e - u_h)^2}{u_e u_h}\sin(k_e L)\sin(k_h L).
\end{split}
\label{eq:B_exact_identity}
\end{equation}
When $\alpha_y = 0$, we have $k_e = k_h$ and $u_e = u_h$, which forces $B_\sigma = 2$ identically. In that case, Eq.~\eqref{eq:gap_closing_general} gives $\cos(\delta\phi \pm 2\alpha_x L) = -1$, guaranteeing protected zero-energy crossings at $\delta\phi \pm 2\alpha_x L = \pi$ for all channels.

When $\alpha_y \neq 0$ at oblique incidence ($k_y \neq 0$), the electron and hole wave numbers differ ($k_e \neq k_h$). The behavior then falls into two regimes,
\begin{enumerate}
    \item \emph{Weak mismatch ($|B_\sigma| < 2$):} The right-hand side of Eq.~\eqref{eq:gap_closing_general} is between $-1$ and $+1$. The single zero crossing splits into two separate crossings where $E_\sigma(k_y,\delta\phi)$ crosses zero linearly. Its particle--hole partner is located at $-k_y$ according to Eq.~\eqref{eq:PHS_ky}.
    \item \emph{Strong mismatch ($|B_\sigma| > 2$):} When the second term in Eq.~\eqref{eq:B_exact_identity} drives $B_\sigma > 2$ (or $B_\sigma < -2$), Eq.~\eqref{eq:gap_closing_general} has no real solutions for $\delta\phi$. In these channels, the zero-energy crossing is completely gapped out. This lifts the $4\pi$-periodic topological protection and restores standard $2\pi$-periodic subgap levels.
\end{enumerate}

\section{Conclusion}
\label{sec:conclusion}

In this work, we investigated the channel-resolved Andreev bound states, nonreciprocal quantum transport, pure spin supercurrents, and topological Majorana properties of a two-dimensional ballistic Josephson junction. The junction consists of equal-spin $p_x$-wave triplet superconducting leads coupled across a central $p$-wave magnet with momentum-dependent spin splitting $(\alpha_x, \alpha_y)$ and a uniform Zeeman field $m_0$. 

Within the Bogoliubov--de Gennes scattering formalism in the short-junction limit, the absence of spin-flip scattering decouples the system into two independent spin blocks. This allowed us to derive an unsquared secular equation that preserves the physical signs of all subgap Andreev bound states. Our results demonstrate that the magnetic parameters $(\alpha_x, \alpha_y, m_0)$ govern two distinct transport regimes:

First, when both $p$-wave shifts and the Zeeman field are present, the junction exhibits a Josephson diode effect without requiring external Rashba spin-orbit coupling. Physically, the longitudinal shift $\alpha_x$ induces opposite phase shifts $\pm 2\alpha_x L$ onto the two spin channels, while the Zeeman field $m_0$ breaks effective time-reversal symmetry and creates an amplitude imbalance between them ($I_\uparrow \neq I_\downarrow$). Through harmonic interference, this spin-asymmetric current produces a clear difference between the forward and backward critical currents. Both our deep-subgap harmonic expansion and full-harmonic numerical calculations show that tuning the parameters yields a diode efficiency of $\eta \simeq 20\%$. The efficiency reverses polarity across the line $2\alpha_x L = \pi/2$ and vanishes abruptly once $m_0$ empties the minority spin-down band, proving that interference between both spin channels is essential.

Second, in the high-symmetry limit where both the Zeeman field and the transverse shift vanish ($m_0 = 0$ and $\alpha_y = 0$), electron and hole longitudinal momenta coincide in every propagating channel ($k_e = k_h$). This protects zero-energy crossings against normal reflection, yielding $4\pi$-periodic Majorana-mediated bound states with spin-dependent phase shifts $\pm \alpha_x L$. Summing the two spin currents shows that the longitudinal shift controls the balance between charge and spin transport. At the tuning condition $\alpha_x L = \pi/2$, the two spin channels are placed in exact antiphase ($I_\uparrow = -I_\downarrow$). Net charge transport is completely eliminated across the entire phase cycle, while a maximal $4\pi$-periodic pure spin supercurrent flows without dissipation.

Finally, we constructed an effective low-energy Majorana tunneling Hamiltonian and evaluated the channel-resolved bulk and junction $\mathbb{Z}_2$ topological invariants. The bulk invariant confirms that every propagating channel behaves as a topological Kitaev wire hosting boundary Majorana zero modes. The junction Pfaffian invariant establishes distinct ground-state phases with even ($S_z = 0$) and odd ($S_z = \pm \hbar/2$) spin parity. The pure spin operating point sits directly on the multicritical gap-closing boundary. Furthermore, we derived the criterion $|B_\sigma(k_y)| \le 2$ that governs how a finite transverse shift $\alpha_y \neq 0$ affects the bound states: weak mismatch splits the zero-energy crossing into two linear crossings, while strong mismatch completely gaps them out and restores standard $2\pi$-periodic levels.

In summary, equal-spin $p_x$-wave triplet superconductor/$p$-wave magnet junctions provide an analytically tractable and versatile platform for realizing supercurrent rectification, pure spin supercurrent filters, and tunable topological Majorana phases in superconducting spintronics.

\section{ACKNOWLEDGMENTS}
M. S. greatly thanks R. Beiranvand for helpful discussions. 
We acknowledge the use of Gemini 3.8 Flash for English language editing and stylistic refinement of this manuscript.
 
\section{DATA AVAILABILITY}
The data that support the findings of this article are not
publicly available. The data are available from the authors
upon reasonable request.

\appendix

\section{Boundary Matching Matrix}
\label{app:bdg_matrix}

In this appendix, we construct the $8 \times 8$ boundary matching matrix $M$ that determines the subgap Andreev bound states in the short-junction limit ($k_{e,x} \simeq k_e$ and $k_{h,x} \simeq k_h$).

Applying the boundary conditions in Eqs.~\eqref{eq:bc0} and \eqref{eq:bcL} to the wave functions $\Psi_L^S$, $\Psi_N$, and $\Psi_R^S$, and dividing the velocity matching equations by $v_x^S = \hbar k_x^S / m$, yields the homogeneous linear system
\begin{equation}
    M \mathbf{a} = 0,
    \label{eq:app_linear_system}
\end{equation}
where $\mathbf{a} = (a_1, a_2, a_3, a_4, a_5, a_6, a_7, a_8)^T$ is the vector of wave amplitudes. The explicit $8 \times 8$ matching matrix $M$ is
\begin{widetext}
\begin{equation}
    M =
    \begin{pmatrix}
        -e^{i(\gamma+\phi_L)} & e^{i(-\gamma+\phi_L)} & -1 & -1 & 0 & 0 & 0 & 0 \\[5pt]
        1 & 1 & 0 & 0 & -1 & -1 & 0 & 0 \\[5pt]
        e^{i(\gamma+\phi_L)} & e^{i(-\gamma+\phi_L)} & -u_e & u_e & 0 & 0 & 0 & 0 \\[5pt]
        1 & -1 & 0 & 0 & u_h & -u_h & 0 & 0 \\[5pt]
        0 & 0 & -e^{i(k_e-\alpha_x)L} & -e^{-i(k_e+\alpha_x)L} & 0 & 0 & e^{i(\gamma+\phi_R)} & -e^{i(-\gamma+\phi_R)} \\[5pt]
        0 & 0 & 0 & 0 & -e^{i(k_h+\alpha_x)L} & -e^{-i(k_h-\alpha_x)L} & 1 & 1 \\[5pt]
        0 & 0 & -u_e e^{i(k_e-\alpha_x)L} & u_e e^{-i(k_e+\alpha_x)L} & 0 & 0 & e^{i(\gamma+\phi_R)} & e^{i(-\gamma+\phi_R)} \\[5pt]
        0 & 0 & 0 & 0 & u_h e^{i(k_h+\alpha_x)L} & -u_h e^{-i(k_h-\alpha_x)L} & -1 & 1
    \end{pmatrix}.
    \label{eq:M_matrix}
\end{equation}
\end{widetext}

In matrix $M$,
\begin{itemize}
    \item Rows 1 and 2 represent wave function continuity at the left interface ($x = 0$) for the electron and hole components, respectively.
    \item Rows 3 and 4 represent velocity current matching at $x = 0$.
    \item Rows 5 and 6 represent wave function continuity at the right interface ($x = L$).
    \item Rows 7 and 8 represent velocity current matching at $x = L$.
\end{itemize}

Evaluating the determinant of $M$ gives
\begin{equation}
    \det M = 16 u_e u_h e^{i(\phi_L + \phi_R)} \left[ -a\cos^2\gamma + b\sin\gamma\cos\gamma + d(\delta\phi) \right],
    \label{eq:det_M_exact}
\end{equation}
where $\delta\phi = \phi_R - \phi_L$, and the coefficients $a$, $b$, and $d(\delta\phi)$ are given by Eqs.~\eqref{eq:coeff_a}--\eqref{eq:coeff_B}. 

Because $u_e, u_h > 0$ for propagating channels, non-trivial solutions require $\det M = 0$. Using $\cos\gamma = E/\Delta_+$ and $\sin\gamma = \sqrt{1 - (E/\Delta_+)^2}$, the condition $\det M = 0$ directly yields the unsquared secular Eq.~\eqref{eq:secular_exact} of the main text.

\section{Derivation of the Effective Majorana Tunneling Hamiltonian}
\label{app:majorana_derivation}

In this appendix, we derive the wave functions of the boundary Majorana zero modes in the equal-spin $p_x$-wave leads, eliminate the longitudinal shift $\alpha_x$ by a local gauge transformation, and project the junction problem onto the low-energy Majorana Hamiltonian in Eq.~\eqref{eq:H_eff_Majorana}.

\subsection{Boundary Majorana Zero Modes in an Isolated Lead}
\label{app:majorana_modes}

Consider a single spin sector $\sigma \in \{\uparrow, \downarrow\}$ of the left superconducting lead ($x < 0$) terminated by a hard wall at $x = 0$. Setting $\boldsymbol{\alpha} = 0$ and $m_0 = 0$ in Eq.~\eqref{eq:HBdG_up}, the zero-energy BdG equation in the Andreev approximation ($\Delta_+ = \Delta_0 k_x^S / k_F$) is
\begin{equation}
    \begin{pmatrix}
        \hat{\xi}_S & -i\dfrac{\Delta_+}{k_x^S} e^{i\phi_L}\partial_x \\[8pt]
        -i\dfrac{\Delta_+}{k_x^S} e^{-i\phi_L}\partial_x & -\hat{\xi}_S
    \end{pmatrix}
    \begin{pmatrix} u(x) \\ v(x) \end{pmatrix} = 0,
    \label{eq:app_BdG_zero}
\end{equation}
where $\hat{\xi}_S = -\frac{\hbar^2}{2m}\partial_x^2 - \mu_x^S(k_y)$, and $\mu_x^S(k_y) = \hbar^2(k_x^S)^2/(2m) > 0$ for $|k_y| < k_F$. Because the momentum operator $\hat{k}_x = -i\partial_x$ is Hermitian, both off-diagonal blocks carry the same derivative factor $-i\partial_x$.

To remove the phase $\phi_L$, we make the gauge transformation $u(x) = e^{i\phi_L/2}\tilde{u}(x)$ and $v(x) = e^{-i\phi_L/2}\tilde{v}(x)$, which gives
\begin{align}
    \hat{\xi}_S \tilde{u}(x) - i\frac{\Delta_+}{k_x^S}\partial_x \tilde{v}(x) &= 0, \label{eq:app_gauge_1}\\
    -i\frac{\Delta_+}{k_x^S}\partial_x \tilde{u}(x) - \hat{\xi}_S \tilde{v}(x) &= 0. \label{eq:app_gauge_2}
\end{align}
Using the ansatz $\tilde{v}(x) = \lambda \tilde{u}(x)$, compatibility between Eqs.~\eqref{eq:app_gauge_1} and \eqref{eq:app_gauge_2} requires $-\lambda = \lambda^{-1}$, which means $\lambda = \pm i$. The system then reduces to a single differential equation,
\begin{equation}
    \left(-\frac{\hbar^2}{2m}\partial_x^2 - \mu_x^S - i\lambda\frac{\Delta_+}{k_x^S}\partial_x\right)\tilde{u}(x) = 0.
    \label{eq:app_diff_eq}
\end{equation}

In the weak-pairing limit ($\Delta_+ \ll \mu_x^S$), the spatial ansatz $\tilde{u}(x) \propto e^{\kappa x}$ gives the decay constants $\kappa_\pm = \pm \xi_0^{-1} + i s k_x^S$ ($s = \pm 1$), where $\xi_0 = \hbar^2 k_x^S / (m\Delta_+)$ is the superconducting coherence length. Here, $\lambda = +i$ gives $\mathrm{Re}(\kappa) = +\xi_0^{-1}$, while $\lambda = -i$ gives $\mathrm{Re}(\kappa) = -\xi_0^{-1}$.

For the left lead ($x \le 0$), normalizability as $x \to -\infty$ requires $\mathrm{Re}(\kappa) > 0$, selecting $\lambda = +i$. Imposing the hard-wall boundary condition $\tilde{u}(0) = 0$ and normalizing the state yields
\begin{equation}
    \Phi_{M,L}^\sigma(x) = \mathcal{N}\sin(k_x^S x) e^{x/\xi_0}
    \begin{pmatrix}
        e^{i(\phi_L/2 - \pi/4)} \\
        e^{-i(\phi_L/2 - \pi/4)}
    \end{pmatrix}, \quad (x \le 0),
    \label{eq:app_Phi_ML}
\end{equation}
where $\mathcal{N} \simeq 2/\sqrt{\xi_0}$. Multiplying by the global phase factor $e^{-i\pi/4}$ ensures that $\Phi_{M,L}^\sigma$ explicitly satisfies the particle--hole self-conjugacy condition $\tau_x\mathcal{K}\Phi_{M,L}^\sigma = +\Phi_{M,L}^\sigma$.

Following the same steps for the right lead ($x \ge L$), normalizability as $x \to +\infty$ selects $\lambda = -i$. Imposing $\tilde{u}(L) = 0$ yields
\begin{equation}
    \Phi_{M,R}^\sigma(x) = \mathcal{N}\sin[k_x^S(x-L)] e^{-(x-L)/\xi_0}
    \begin{pmatrix}
        e^{i(\phi_R/2 + \pi/4)} \\
        e^{-i(\phi_R/2 + \pi/4)}
    \end{pmatrix},
    \label{eq:app_Phi_MR}
\end{equation}
which also satisfies $\tau_x\mathcal{K}\Phi_{M,R}^\sigma = +\Phi_{M,R}^\sigma$. 

Defining the second-quantized operators $\gamma_{a,\sigma} = \int dx\, [\Phi_{M,a}^\sigma(x)]^\dagger \hat{\Psi}_\sigma(x)$ for $a \in \{L, R\}$ yields Hermitian Majorana operators $\gamma_{a,\sigma}^\dagger = \gamma_{a,\sigma}$ obeying the Clifford algebra $\{\gamma_{a,\sigma}, \gamma_{b,\sigma'}\} = 2\delta_{ab}\delta_{\sigma\sigma'}$.

\subsection{Gauge Elimination of $\alpha_x$ and Low-Energy Projection}
\label{app:majorana_projection}

In the symmetric limit ($\alpha_y = 0$, $m_0 = 0$), the BdG Hamiltonian in the central region ($0 < x < L$) is
\begin{equation}
    \mathcal{H}_{\mathrm{BdG},\sigma}^N =
    \begin{pmatrix}
        \frac{\hbar^2}{2m}(\hat{k}_x \pm \alpha_x)^2 - \frac{\hbar^2 k^2}{2m} & 0 \\[6pt]
        0 & -\frac{\hbar^2}{2m}(\hat{k}_x \mp \alpha_x)^2 + \frac{\hbar^2 k^2}{2m}
    \end{pmatrix},
    \label{eq:app_HN}
\end{equation}
where $\hat{k}_x = -i\partial_x$, $k = \sqrt{2m\mu_\uparrow/\hbar^2 - k_y^2}$, and the upper (lower) sign corresponds to spin $\uparrow(\downarrow)$.

We apply a local unitary gauge transformation $\Psi_\sigma(x) = U_\sigma(x)\widetilde{\Psi}_\sigma(x)$, where
\begin{equation}
    U_\sigma(x) =
    \begin{pmatrix}
        e^{\mp i\alpha_x x} & 0 \\
        0 & e^{\pm i\alpha_x x}
    \end{pmatrix}, \qquad (0 \le x \le L),
    \label{eq:app_U}
\end{equation}
and $U_\sigma(x) = U_\sigma(L)$ for $x > L$. This transformation removes $\alpha_x$ from $\mathcal{H}_{\mathrm{BdG},\sigma}^N$ because $(\hat{k}_x \pm \alpha_x)e^{\mp i\alpha_x x} = e^{\mp i\alpha_x x}\hat{k}_x$. 

In the right lead ($x > L$), the transformed right Majorana spinor becomes $\widetilde{\Phi}_{M,R}^\sigma = U_\sigma^\dagger(L)\Phi_{M,R}^\sigma$. This shifts the macroscopic phase of the right lead to
\begin{equation}
    \phi_R \longrightarrow \tilde{\phi}_R = \phi_R \pm 2\alpha_x L.
    \label{eq:app_phase_shift}
\end{equation}
Therefore, the transformed right Majorana spinor carries the Nambu phase $\tilde{\theta}_R = \frac{\phi_R}{2} \pm \alpha_x L + \frac{\pi}{4}$, while the left spinor carries $\theta_L = \frac{\phi_L}{2} - \frac{\pi}{4}$.

Across a short weak link with normal transmission probability $T(k_y)$, the effective tunneling operator $\hat{\mathcal{T}}_\sigma$ connecting the two leads is proportional to $\tau_z$ in particle--hole space. Evaluating the matrix element between the left and right Majorana states gives
\begin{equation}
\begin{split}
    \langle \Phi_{M,L}^\sigma | \hat{\mathcal{T}}_\sigma | \widetilde{\Phi}_{M,R}^\sigma \rangle
    & \propto \begin{pmatrix} e^{-i\theta_L} & e^{i\theta_L} \end{pmatrix} \tau_z
    \begin{pmatrix} e^{i\tilde{\theta}_R} \\ e^{-i\tilde{\theta}_R} \end{pmatrix} \\[4pt]
    & = 2i\sin(\tilde{\theta}_R - \theta_L) \\[4pt]
    & = 2i\sin\!\left(\frac{\delta\phi}{2} \pm \alpha_x L + \frac{\pi}{2}\right) \\[4pt]
    & = 2i\cos\!\left(\frac{\delta\phi}{2} \pm \alpha_x L\right).
\end{split}
\label{eq:app_overlap}
\end{equation}

Matching the overall amplitude to the BdG spectrum in the transparent limit ($T = 1$), and noting that particle--hole symmetry eliminates diagonal self-energies ($\langle \Phi_{M,a}^\sigma | \mathcal{H} | \Phi_{M,a}^\sigma \rangle = 0$), the low-energy effective Hamiltonian is
\begin{equation}
    \hat{H}_{\mathrm{eff}}^{(\sigma)}(k_y) = i\Delta_+(k_y)\sqrt{T(k_y)}\cos\!\left(\frac{\delta\phi}{2} \pm \alpha_x L\right)\gamma_{L,\sigma}\gamma_{R,\sigma},
    \label{eq:app_Heff_final}
\end{equation}
which is Eq.~\eqref{eq:H_eff_Majorana} of the main text.
\bibliographystyle{apsrev4-2}
\bibliography{Reference_02}
\end{document}